\documentclass[english,aps,superscriptaddress,prl,twocolumn]{revtex4-2}
\usepackage{amsmath}

\usepackage{newtxmath}
\usepackage[T1]{fontenc}
\usepackage[utf8]{inputenc}
\usepackage{xcolor}
\usepackage{verbatim}
\usepackage{bm}
\usepackage{graphicx}

\makeatletter
\renewcommand{\figurename}{FIG.}
\usepackage[colorlinks=true,linkcolor=blue,citecolor=blue,urlcolor=blue]{hyperref}
\usepackage{booktabs}
\makeatletter
\newcommand{\EMcaption}[2]{\begingroup\def\@captype{#1}\caption{#2}\endgroup}
\makeatother

\definecolor{revision}{RGB}{0,105,85}
\newif\ifrevisionmarks
\revisionmarksfalse

\makeatother

\usepackage{babel}
\begin{document}
\title{Flat-Band Anderson Metal with Quantum Metric}
\author{Bo Fu}
\email{fubo@gbu.edu.cn}

\affiliation{School of Sciences, Great Bay University, Dongguan, China}
\author{Yulin Qin}
\affiliation{Department of Physics, Fudan University, Shanghai 200433, China}
\affiliation{Department of Physics, Westlake University, Hangzhou 310024, Zhejiang,
China}
\author{Jian Li}
\affiliation{Department of Physics, Westlake University, Hangzhou 310024, Zhejiang,
China}
\author{Chang-An Li}
\email{changanli@ustc.edu.cn}

\affiliation{Hefei National Laboratory, Hefei, Anhui 230088, China}
\affiliation{School of Emerging Technology, University of Science and Technology
of China, Hefei, Anhui 230026, China}
\date{\today}
\begin{abstract}
Disorder is usually expected to suppress quantum transport and eventually
localize electronic states in two dimensions (2D). Here, we show instead
that disorder drives a localized flat band with nontrivial quantum
metric into a metallic state, which maybe called the flat-band Anderson
metal. Explicitly, we demonstrate this effect in a 2D dice lattice
model hosting isolated flat bands. In the diffusive regime, the flat-band
Anderson metal obeys a quantum-geometric Einstein relation, with the
new diffusive constant governed by intrinsic quantum metric. A Cooperon
analysis further reveals that the quantum-metric length replaces the
conventional mean free path in the logarithmic weak antilocalization
interference correction. With increasing disorder strength, the finite-size
scaling of localization length and conductance identifies a clear
metal-insulator transition. Remarkably, the conductance beta function
of flat band exhibits a particular hybridized scaling behavior distinct
from that of conventional 2D symplectic class. Our work provides a
geometric perspective on the quantum transport and phase transitions
of flat-band materials in presence of disorder. 
\end{abstract}
\maketitle
\global\long\def\figurename{FIG.}%

\textit{\textcolor{blue}{Introduction.---}}Anderson localization
embodies the tendency of disorder to suppress transport through coherent
multiple scattering \citep{Anderson58pr,Abrahams79prl,Evers08rmp}.
In an ordinary metal, localization develops from semiclassical diffusion,
for which the Drude transport conductivity obeys the Einstein relation
$\sigma=e^{2}\rho\mathcal{D}$, with a diffusive constant $\mathcal{D}\sim v^{2}_{F}\tau$
set by Fermi velocity $v_{F}$ and transport time $\tau_{\mathrm{tr}}$
\citep{Coleman15mbp}. Notably, direct generalization of such wisdom
in some unconventional scenarios, for instance in the flat-band systems
with $v_{F}=0$, could be challenging since the conventional diffusion
constant $\mathcal{D}$ is absent. Flat-band systems have been a long-standing
focus for exploring novel physics and strongly correlated phenomena
\citep{Sutherland86prb,WuC07prl,SunK11prl,Roy14prb,Peotta15NC,Julku16prl,Leykam18ap,Cao18Nature,XieF19prl,Balents20NP,ChenG20Nature,ChenS24prl,Crepel25prx},
with renewed interest in searching for fractional Chern insulators
\citep{Neupert11prl,Tang11prl,Cai23Nature}. Unlike the ordinary metal,
an ideal flat band has a zero Fermi velocity, and its degenerate eigenstates
can be chosen as compact localized states, a hallmark of flat-band
localization \citep{Bodyfelt14prl,Maimaiti17prb,Rontgen18prb}. Nevertheless,
flat-band Bloch states can possess nontrivial quantum geometry, described
by quantum geometric tensor, whose real part defines quantum metric
while the imaginary part encodes the Berry curvature \citep{Provost1980MP,Marzari97prb,Resta11EJP,Tovmasyan16prb,LiangL17prb,Ozawa21prb,Herzog-Arbeitman22prl,Yugo24prx,Komissarov24NC,Yu25njp,Gong26prx,JiaJ26prl,LiCA26arxiv,Gao26rmp}.
Recent studies have shown possible direct connections between quantum
metric and transport properties in flat-band systems \citep{Bouzerar21prb,Mitscherling22prb,Mera22prb,Bouzerar22prb,Huhtinen23prb,Guerrero25prl,LeeS26prl,chau26arxiv,yin26arxiv}.
Yet the fundamental role of quantum metric in reshaping the general
quantum transport of flat-band systems in presence of disorder remains
unresolved. Particularly, how does the quantum metric modify the quantum
interference in 2D flat-band systems and then how does it imprint
on Anderson transitions and the corresponding scaling behaviors are
still crucial open questions.

\begin{figure}
\includegraphics[width=8.5cm]{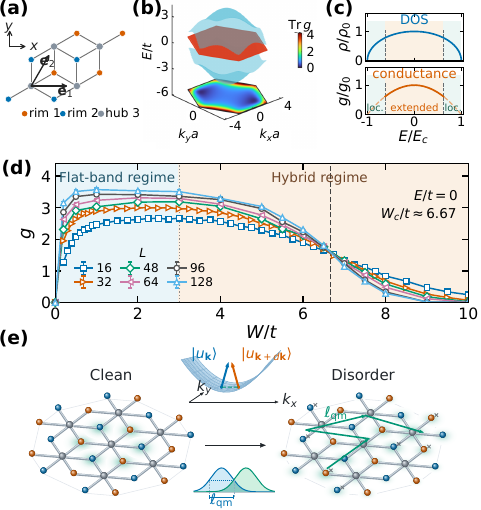}\caption{(a) Schematic of the dice lattice, which indicates the three sites
rims 1 and 2, hub 3, and primitive vectors $\mathbf{e}_{1,2}$. (b)
Band structure of the dice lattice model. The isolated flat band locates
at center, and the color map below shows corresponding quantum metric
trace $\mathrm{Tr}(g^{f})$. (c) Schematic of density of states (DOS)
$\rho/\rho_{0}$ and conductance $g/g_{0}$ versus $E/E_{c}$, normalized
by their band-center values. $E_{c}$ is the broadened flat-band width;
dashed guides mark mobility edges. (d) Dimensionless contact-corrected
conductance $g$ at $E=0$ versus disorder strength $W$ at different
widths $L$ in lattice units. Backgrounds distinguish flat-band and
hybridized regimes across $W/t\simeq3$; the dashed line marks $W_{c}/t\simeq6.67$.
The point $(W,g)=(0,0)$ denotes the clean flat-band limit and is
excluded from the fits. (e) Geometric diffusion schematic: clean Bloch
states occupy rim sites and leave hub sites empty; disorder redistributes
wave function weight onto the hub sites. Arrows $|u_{\mathbf{k}}\rangle$
and $|u_{\mathbf{k}+d\mathbf{k}}\rangle$ represent nearby cell-periodic
Bloch states. Overlapping Wannier functions illustrate their spatial
spread and the geometric localization scale. The length scale $\ell_{{\rm qm}}$
is defined by the integrated metric.\label{fig1:Dice-lattice}}
\end{figure}

In this work, we address these questions by considering a 2D flat-band
dice lattice model with Rashba spin-orbit coupling (SOC) in presence
of Anderson disorder {[}Fig. \ref{fig1:Dice-lattice}(a){]}. In the
clean limit, the model host isolated flat bands at zero energy $E=0$,
endowed with a nontrivial quantum metric {[}Fig. \ref{fig1:Dice-lattice}(b){]}.
We find that adding disorder broadens the flat-band spectrum and enables
quantum transport within a finite energy window, giving rise to a
flat-band Anderson metal {[}Fig. \ref{fig1:Dice-lattice}(c-e){]}.
In the weak-disorder diffusive regime, flat-band transport obeys a
new quantum-geometric Einstein relation, in which the quantum metric
determines the diffusion constant $\mathcal{D}$. The Cooperon stiffness
for quantum interference is also governed by the quantum metric, and
the quantum-metric length sets the short-distance cutoff of weak-antilocalization
correction. With increasing disorder strength, the flat-band Anderson
metal undergoes an metal-insulator transition (MIT), dictated by finite-size
scaling of localization length and conductance. The conductance beta
function exhibits a particularly hybridized form, connecting the isolated-flat-band
flow to the conventional symplectic transition. Notably, the quantum
metric itself also exhibits distinct scaling behavior under different
phases, thus providing a complementary signature for MIT. Our findings
reveal the crucial role of quantum metric in shaping the diffusive
transport, quantum interference, and Anderson transition of flat-band
systems.

\textit{\textcolor{blue}{Model and general analysis.---}}We consider
a 2D dice lattice model as shown in Fig. \ref{fig1:Dice-lattice}(a).
Each unit cell contains two coordination-three rim sites labeled as
$1$ and $2$, and one coordination-six hub site labeled as $3$.
Each site hosts a single spinful $s$-orbital. The Hamiltonian incorporating
nearest-neighbor hopping and Rashba SOC reads \citep{WangF11prb}

\begin{equation}
H_{0}=-t\sum_{\langle ij\rangle}c^{\dagger}_{i}c_{j}-i\lambda\sum_{\langle ij\rangle}c^{\dagger}_{i}\left(\hat{\mathbf{D}}_{ij}\cdot\boldsymbol{\sigma}\right)c_{j}+\mathrm{H.c.}-\epsilon\sum_{i\in V_{3}}c^{\dagger}_{i}c_{i},\label{eq:model_clean}
\end{equation}
where $c^{\dagger}_{i}=(c^{\dagger}_{i\uparrow},c^{\dagger}_{i\downarrow})$
create electrons at site $i$ with spin $\uparrow/\downarrow$, $t$
is the nearest-neighbor hopping amplitude, $\lambda$ denotes the
Rashba SOC strength, and $\epsilon$ is the on-site energy offset
of the hub sublattice $V_{3}$. The unit vector $\hat{\mathbf{D}}_{ij}$
specifies the spin-orbit field on nearest-neighbor bond $\langle ij\rangle$
and is fixed by the lattice symmetry, and $\bm{\sigma}$ are spin
Pauli matrices. Transforming the Hamiltonian Eq. (\ref{eq:model_clean})
in momentum space, this model yields three doubly degenerate energy
bands {[}see Fig. \ref{fig1:Dice-lattice}(b){]}. Since the unit cell
has twice as many rim sites as hub sites, there are two exactly flat
bands pinned at $E=0$ even in the presence of Rashba SOC. Correspondingly,
their Bloch wave functions form compact localized states due to destructive
interference \citep{Bodyfelt14prl}. The flat band has zero group
velocity thus a vanishing dc conductance, demonstrating the flat-band
localization \citep{Bodyfelt14prl,Maimaiti17prb,Rontgen18prb}. Nevertheless,
as shown in Fig. \ref{fig1:Dice-lattice}(b), the flat band possess
a nonzero quantum metric calculated as \citep{Graf21prb,Mitscherling25prb} 

\begin{equation}
g^{f}_{\alpha\beta}(\mathbf{k})=\frac{1}{2}{\rm Tr}[\partial_{\alpha}P_{f}({\bf k})\partial_{\beta}P_{f}({\bf k})],
\end{equation}
where ${\bf k}=(k_{x},k_{y})$ is the Bloch wavevector, $\partial_{\alpha,\beta}\equiv\partial_{k_{\alpha,\beta}}$,
and $P_{f}({\bf k})$ projects onto the 2D flat-band subspace. This
nontrivial quantum metric will fundamentally modify the transport
properties of flat bands, as we discuss below.

To this end, we introduce the Anderson-type disorder on all sites
as $H_{\mathrm{dis}}=\sum_{i}V_{i}c^{\dagger}_{i}c_{i}$ with $V_{i}\in[-W/2,W/2],$
where $W$ controls the disorder strength and the same onsite potential
$V_{i}$ acts on both spins of atom $i$. The disorder average satisfies
$\langle V_{i}\rangle=0$ and $\langle V_{i}V_{j}\rangle=\delta_{ij}\frac{W^{2}}{12}$.
The full Hamiltonian is $H=H_{0}+H_{\mathrm{dis}}$. The disorder
breaks translational invariance but preserves time-reversal symmetry.
For finite SOC $\lambda$ and zero Zeeman field, the system therefore
falls into the symplectic class AII \citep{Atland97prb}. 

\textit{\textcolor{blue}{Flat-band transport and quantum-geometric
Einstein relation.---}}We first present analytic results illustrating
the impact of weak disorder, i.e. $W\lesssim t$, on the quantum transport
of flat bands with quantum metric. For an isotropic conventional metal
in 2D, $\mathcal{D}=v^{2}_{F}\tau_{{\rm tr}}/2$ \citep{Coleman15mbp}.
In a flat band, $v_{F}=0$ eliminates this propagation mechanism,
but an elastic scattering lifetime can still be defined from the disorder
self-energy. We evaluate that self-energy in the self-consistent Born
approximation (SCBA) \citep{Groth09prl,LiuS16prl,LiCA20prl}, details
are given in the Supplemental Material (SM) \citep{Flat2026SM}. We
use $G^{R/A}(E,\mathbf{k})=[E-H_{0}(\mathbf{k})-\Sigma^{R/A}(E)]^{-1}$
for the disorder-averaged retarded/advanced Green functions, with
$\Sigma^{R/A}$ their self-energies. Projecting onto the isolated
flat band gives the scalar retarded self-energy

\begin{equation}
\Sigma^{R}_{f}(E)=\frac{1}{2}\left(E-i\sqrt{E^{2}_{c}-E^{2}}\right),\qquad E_{c}=\frac{W}{\sqrt{6}}.\label{eq:SCBA_flat_solution}
\end{equation}
Here $E_{c}$ is the half-width of the disorder-broadened flat-band
spectrum, and Eq.~(\ref{eq:SCBA_flat_solution}) applies for $|E|<E_{c}$.
The broadening $\Gamma_{f}(E)\equiv-\mathrm{Im}\Sigma^{R}_{f}(E)$
defines the elastic single-particle lifetime $\tau(E)=\hbar/[2\Gamma_{f}(E)]$.
At the band center we write $\tau\equiv\tau(0)$. Thus $\Gamma_{f}(0)=W/(2\sqrt{6})$
and $\tau\propto W^{-1}$, in contrast to the conventional Born broadening
proportional to $W^{2}$ \footnote{The flat band has a macroscopic degeneracy and singular density of
states. Thus the self-energy that broadens the band also provides
the infrared scale that regularizes the flat-band density of states
as $\rho_{f}=\rho_{0}\sqrt{1-E^{2}/E^{2}_{c}}$, where $\rho_{0}=\frac{4}{\pi A_{c}E_{c}}$
with $A_{c}$ the real-space unit-cell area.}.

The Drude conductivity can be obtained by the Kubo formalism \citep{Flat2026SM}.
Projecting the Kubo response further onto the isolated disorder-broadened
flat band gives a new quantum-geometric Einstein relation

\begin{equation}
\sigma^{{\rm bare}}_{\alpha\alpha}(E)=e^{2}\rho_{f}(E)\mathcal{D}^{f}_{\alpha\alpha}(E).\label{eq:geometric_Einstein}
\end{equation}
The superscript ``bare'' denotes the current response before impurity
vertex corrections. $\mathcal{D}^{f}_{\alpha\alpha}(E)\equiv\ell^{\,2}_{{\rm qm},\alpha}/[2\tau(E)]$
is a new diffusion constant defined by the quantum-metric length $\ell_{{\rm qm},\alpha}$
and the lifetime $\tau$, which is consistent with the metric-determined
diffusion constant in the 1D case \citep{chau26arxiv}. Explicitly,
the quantum metric length is determined as $\ell_{{\rm qm},\alpha}=\frac{\sqrt{A_{c}\mathcal{G}_{\alpha\alpha}}}{2\pi}$
with $\mathcal{G}_{\alpha\alpha}=\int_{{\rm BZ}}d^{2}k\,g^{f}_{\alpha\alpha}(\mathbf{k})$
and $A_{c}$ the unit cell area. Notably, $\ell_{{\rm qm}}$ places
the role of conventional mean free path $\ell_{{\rm tr}}=v_{F}\tau_{{\rm tr}}$
and redefines the length scale in the flat-band transport. Remarkably,
Eq. (\ref{eq:geometric_Einstein}) indicates that the flat band acquires
a finite conductance determined by intrinsic quantum metric in presence
of disorder scattering. Figure \ref{fig1:Dice-lattice}(e) illustrates
this geometric mechanism: neighboring Wannier functions have a finite
spatial extent, while the nearby Bloch-state arrows indicate the momentum-space
variation measured by the quantum metric. Clean flat-band states occupy
the rim sites and destructive interference suppresses propagation,
whereas disorder perturbs this interference and enables transport
through interband processes encoded in the quantum metric.

From Eq. (\ref{eq:SCBA_flat_solution}), the diffusion constant shows
semicircular energy dependence as $\mathcal{D}^{f}_{\alpha\alpha}(E)=\mathcal{D}_{0}\sqrt{1-E^{2}/E^{2}_{c}}$
where $\mathcal{D}_{0}=E_{c}\ell^{2}_{{\rm qm},\alpha}/(2\hbar)$.
Further simplification of Eq. (\ref{eq:geometric_Einstein}) yields
the bare conductivity

\begin{alignat}{1}
\sigma^{{\rm bare}}_{\alpha\alpha}(E) & =\frac{e^{2}}{h}\frac{\mathcal{G}_{\alpha\alpha}}{\pi^{2}}\left(1-\frac{E^{2}}{E^{2}_{c}}\right),\label{eq:sigma_flat}
\end{alignat}
which describes a diffusive and disorder-broadened limit in which
the quantum transport of flat bands becomes possible. It suggests
that disorder determines the energy window over which the conductivity
gets nonzero, while quantum geometry controls its scale. The semicircular
DOS and parabolic bare response underlie the schematic profiles in
Fig. \ref{fig1:Dice-lattice}(c). Both the DOS and diffusion constant
vanish as $\sqrt{E_{c}-|E|}$ at either band edge, so their product
vanishes linearly there. The dashed mobility-edge guides distinguish
the central extended region from localized tails; those boundaries
are determined by finite-size scaling below. At the band center, $\rho_{f}(0)\propto W^{-1}$
because the fixed flat-band spectral weight is compressed into a disorder-broadened
window of width $E_{c}\propto W$, whereas $\mathcal{D}^{f}(0)\propto W$
because disorder activates quantum-geometric propagation between otherwise
dispersionless states. Their product is therefore independent of $W$
at the bare-bubble level set by the integrated quantum metric \citep{Mera22prb}.
The limit $W\rightarrow0^{+}$ should be distinguished from the exactly
clean system. Note that at the strictly $W=0$, no diffusion pole
exists and the perfectly flat band carries no longitudinal current.
These results stand out the geometric mechanism: disorder supplies
the finite lifetime, while the quantum metric supplies the distance
$\ell_{\mathrm{qm}}$ over which states can spread. 

\textit{\textcolor{blue}{Geometric quantum interference.---}}The
quantum-geometric Einstein relation in Eq. (\ref{eq:geometric_Einstein})
determines the microscopic conductivity of the disorder-broadened
flat band. Its long-distance fate, however, is governed by quantum
interference effect. To evaluate this contribution, we calculate the
Cooperon $\Gamma_{C}({\bf q},\omega)$ at momentum ${\bf q}$ and
frequency $\omega$. It obeys the Bethe-Salpeter equation $\Gamma_{C}({\bf q},\omega)=[1-K_{C}({\bf q},\omega)]^{-1}\Gamma_{0}$,
where $K_{C}({\bf q},\omega)$ is the Cooperon ladder kernel and $\Gamma_{0}$
the scalar disorder vertex. Overlaps between flat-band projectors
$P_{f}({\bf k})$ at nearby momenta determines the long-wavelength
Cooperon, which describes interference between time-reversed scattering
paths. Its quadratic momentum dependence is governed by the quantum
metric. Moreover, the metric also enters the bare Hikami box through
virtual interband current matrix elements, despite the vanishing flat-band
group velocity (see End Matter).

The SCBA Ward identity together with time-reversal symmetry guarantees
an exact soft mode of $K_{C}({\bf q},\omega)$ at ${\bf q}=0$ and
$\omega=0$. For isotropic diffusion with a soft mode, combining the
Cooperon with full Hikami-box contribution yields the leading interference
correction

\begin{equation}
\delta\sigma^{{\rm QI}}_{\alpha\alpha}(L)\simeq+\frac{e^{2}}{\pi h}\ln\frac{L}{\ell_{{\rm qm}}}.\label{eq:flat_WAL}
\end{equation}
Here, the quantum-metric length $\ell_{{\rm qm}}$ sets the microscopic
cutoff to logarithmic accuracy, while the sample size $L$ provides
the infrared cutoff in a coherent sample. Thus, $\ell_{\mathrm{qm}}$
replaces the conventional ballistic mean free path as the short-distance
scale of quantum interference. The positive sign identifies weak antilocalization
in class AII. Note that this result holds for $L\gg\ell_{{\rm qm}}$
within a diffusive regime, provided that the correction remains perturbative.

\begin{figure}
\includegraphics[width=8.5cm]{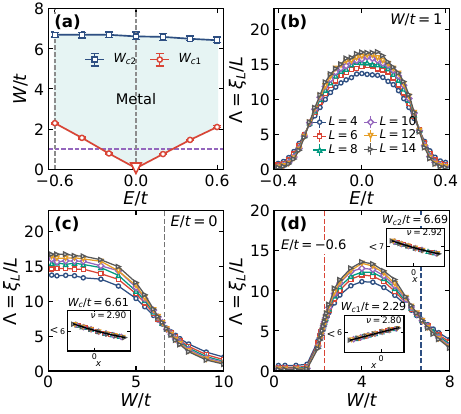}

\caption{(a) Energy-disorder phase diagram of the system near flat band. Boundaries
$W_{c1,c2}$ enclose the metallic region from the outside insulating
region. The downward marker at $E=0$ denotes the lowest tested metallic
disorder, $W/t=0.05$, not a critical point. Dashed lines indicates
the lines in (b)--(d). (b) Normalized localization length $\Lambda=\xi_{L}/L$
versus $E$ at $W/t=1$. Each point combines two bars of $10^{6}$
measured layers. (c) $\Lambda=\xi_{L}/L$ versus $W$ at $E=0$. The
fitting gives $W_{c}/t\simeq6.614$ and $\nu=2.90$. (d) $\Lambda=\xi_{L}/L$
versus $W$ at $E/t=-0.6$. The reentrant transitions occur at $W_{c1,c2}/t\simeq2.294,6.693$,
with $\nu_{1,2}=2.80,2.92$, respectively. Insets: scaling collapses
versus $x=[(W-W_{c})/W_{c}]L^{1/\nu}$. The model parameters are chosen
as $\lambda=0.3t$ and $\epsilon=0.6t$. \label{fig:Anderson_phase}}
\end{figure}

\textit{\textcolor{blue}{Flat-band Anderson transition.---}}We next
investigate numerically whether increasing the disorder strength drives
the flat-band Anderson metal to an insulator and how quantum metric
shapes the associated scaling behavior. Consider a ribbon geometry
of width $L_{y}=L$ and length $L_{x}\gg L$, and calculate the normalized
localization length $\Lambda=\xi_{L}/L$ \footnote{Because the inter-slice hopping matrix is singular, the conventional
transfer-matrix method to get $\Lambda$ cannot be directly used.
We group two zigzag layers and eliminate the rim sector by an exact
Schur complement, obtaining an effective hub transfer relation stabilized
by QR factorization \citep{Flat2026SM}}. Whether the flat band are delocalized (metallic) or localized (insulating)
can be diagonalized from the renormalized localization length $\Lambda=\xi_{L}/L$.
With increasing transverse size $L$, $\Lambda$ decreases in the
insulating phase while increases in the metallic phase \citep{Asada2004Beta}.

Figure \ref{fig:Anderson_phase}(c) shows the scaling behavior of
$\Lambda$ for flat band at $E=0$. Remarkably, it indicates a metallic
phase over a large range of disorder strength for $W<W_{c}$. We refer
such metallic phase as \textit{flat-band Anderson metal}: a disorder-induced
delocalized state in the initially localized flat bands. It is also
consistent with the diffusive transport described by Eqs. (\ref{eq:geometric_Einstein})
and (\ref{eq:sigma_flat}). The system undgergoes a metal-insulator
transition (MIT) phase transition at $W_{c}/t\simeq6.61$, then enters
an Anderson insulating phase. Near the transition point $W_{c}$,
the corresponding thermodynamic length scale diverges as $\xi_{L}\sim|W-W_{c}|^{-\nu}$,
where $\nu$ is the critical exponent. We analyze the data using the
standard finite-size scaling method \citep{MacKinnon83ZP,Yamakage13prb}.
The collapse in the inset of Fig. \ref{fig:Anderson_phase}(c) yields
$\nu\simeq2.90$, close to the established class-AII exponent \citep{Yoichi02prl}.
Note that at large $W$, the states from dispersive could have been
involved due to strong scatterings.

Away from resonance, the cut at $E/t=-0.6$ in Fig. \ref{fig:Anderson_phase}(d)
begins in an insulating regime because the Fermi energy lies in the
clean gap between the flat and dispersive bands {[}Fig. \ref{fig1:Dice-lattice}(b){]}.
Increasing disorder broadens the flat-band spectrum, producing two
transitions at $W_{c1}/t\simeq2.29$ and $W_{c2}/t\simeq6.69$, and
hence an insulator-metal-insulator sequence. The two insets show the
scaling collapses at these transitions \footnote{Note that the corresponding critical exponents at two transition points
are $\nu_{1}=2.80$ and $\nu_{2}=2.92$. The conditional 95\% intervals
are $[2.52,3.11]$ and $[2.74,3.13]$, respectively.}. A complementary energy scan at $W/t=1$ in Fig. \ref{fig:Anderson_phase}(b)
shows increasing $\Lambda$ with $L$ near the flat-band energy and
decreasing $\Lambda$ in the spectrum tails, identifying the mobility
edges. Combining the disorder-driven crossings at different energies
gives the phase diagram in Fig. \ref{fig:Anderson_phase}(a). Notably,
its lower boundary $W_{c1}(E)$ tends to zero at $E=0$ and rises
with energy detuning, consistent with the disorder-broadened energy
window in Eq. (\ref{eq:SCBA_flat_solution}); the upper boundary $W_{c2}(E)$
depends only weakly with energy.

\begin{figure}
\includegraphics[width=8.5cm]{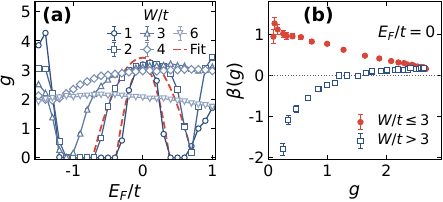}\caption{(a) Dimensionless conductance $g$ as a function of $E$ at different
disorder strength $W$. We use the center size $40\times40$ and averaged
over 1000 disorder realizations. Dashed lines are unweighted fits
to $g_{0}(1-E^{2}/E^{2}_{c})$ over $E/t\in[-0.4,0.4]$ for $W/t=1$
and $[-0.7,0.7]$ for $W/t=2$. (b) The conductance beta function
as a function of $g$ at $E=0$. The isolated-flat-band branch (red
circles) remains positive; the hybridized branch (blue squares) crosses
the class-AII fixed point $g^{*}$. The model parameters are the same
as in Fig. \ref{fig:Anderson_phase}. \label{fig:conductance_scaling}}
\end{figure}

\textit{\textcolor{blue}{Conductance scaling and hybridized beta function.---}}We
further characterize the disorder-induced transport of the flat band
using the finite-size scaling of the two-terminal conductance $G(L,W)=\frac{e^{2}}{h}{\rm Tr}\left(TT^{\dagger}\right)$,
where $T$ is the transmission matrix. In Figs. \ref{fig1:Dice-lattice}(d)
and \ref{fig:conductance_scaling}(a-b), we use the dimensionless
contact-corrected conductance $g=[\langle{\rm Tr}(TT^{\dagger})\rangle^{-1}-N^{-1}_{{\rm ch}}]^{-1}$,
where $N_{{\rm ch}}=N_{{\rm ch}}(E,\mu_{{\rm lead}},L)$ counts the
conducting lead modes. At $E=0$, the clean flat band has $g=0$ because
its group velocity vanishes. An arbitrarily weak disorder activates
a finite transport channel, although $g\to0$ as $W\to0^{+}$ in a
finite sample. This behavior is consistent with disorder-enhanced
conductance in other flat-band systems \citep{Goda06prl,Guerrero25prl,Hou26prb}.
Figure~\ref{fig1:Dice-lattice}(d) shows the rapid growth of $g$
and its crossover from flat-band transport to hybridized transport.
The background boundary $W/t\simeq3$ marks this crossover rather
than a phase transition. In the flat-band regime (light-blue color),
$g$ rises rapidly and becomes weakly dependent on disorder, consistent
with the geometric transport scale. At stronger disorder, the curves
for different size cross near the marked transition and decrease in
the insulating regime. The complementary energy scans in Fig. \ref{fig:conductance_scaling}(a)
reveal a conducting window with finite conductance. The central conducting
window broadens with $W$, and the profiles are well-described by
the fit $g=g_{0}(1-E^{2}/E^{2}_{c})$ in the isolated-flat-band regime
{[}red dashed curves{]}, as motivated by Eq. (\ref{eq:sigma_flat}).

The size-dependent curves in Fig. \ref{fig1:Dice-lattice}(d) reveals
the finite-size flow: at weak disorder, conductance increases with
$L$, whereas this trend reverses beyond the crossing. The clean point
$g=0$ is therefore singular, with disorder activating metallic flow
at the flat-band resonance. Define the beta function $\beta(g)=d\ln g/d\ln L$.
The red circles in Fig. \ref{fig:conductance_scaling}(b) show $\beta>0$
down to the smallest sampled $g$ on the isolated-flat-band branch.
This numerical trend is consistent with weak anti-localization in
Eq. (\ref{eq:flat_WAL}). At stronger disorder, hybridization with
dispersive bands produces the blue-square branch, which changes sign
across the transition. The sign change separates metallic and insulating
flows and supports the strong-disorder transition also seen in Fig.
\ref{fig:Anderson_phase}(c). The finite-size scaling of conductance
in Fig. \ref{fig1:Dice-lattice}(d) gives $W_{c}/t=6.67$ and $g^{*}\simeq1.58$
\footnote{The critical conductance depends on geometry and contact convention
and is not imposed as a universal constant. Note that it is close
to the observed value $g^{*}\simeq1.42$ in 2D SU(2)/sympletic models
\citep{Markos2006Critical}}. The coexistence of the anomalous $E=0$ flat-band branch and the
conventional hybridized branch in Fig. \ref{fig:conductance_scaling}(b)
indicates that the crossover cannot be described globally by $g$
alone. The anomalous positive-$\beta$ flow is confined to the flat-band
resonance.%

At finite $W$ the broadened-band tails are localized, producing the
mobility edges identified by the localization length calculation.
In the absence of a conventional band velocity and ballistic mean
free path, the quantum-metric length supplies the microscopic transport
scale, while the dimensionless Thouless conductance controls localization.
This motivates a heuristic geometric analogue of the Ioffe-Regel criterion
$g(E_{m})\simeq g^{*}$. Combining with the fitted parabolic profile
gives the estimation of mobility edge

\begin{equation}
|E_{m}|\simeq E_{c}\sqrt{1-\frac{g^{*}}{g_{0}}}.
\end{equation}
This estimate requires $g_{0}$ and $g^{*}$ to be evaluated using
the same conductance convention. The mobility edges itself are determined
unambiguously by the energy-resolved finite-size scaling.

\begin{figure}
\includegraphics[width=8.5cm]{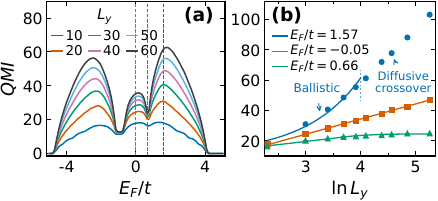}\caption{(a) Occupied-state quantum metric integral (QMI) $\mathcal{G}$ versus
$E_{F}/t$ at $W/t=2$ for different sizes $L_{y}$.Vertical guides
mark the energies selected in (b) (b) QMI versus $\ln L_{y}$ for
different transport regimes, where $L_{y}=L$ is plotted on a logarithmic
axis. It shows approximately ballistic growth at $E_{F}/t=1.57$ (blue),
logarithmic growth at $E_{F}/t=-0.05$ (orange), and saturation at
$E_{F}/t=0.65$ (green). The ballistic fit is restricted to $\ln L_{y}\lesssim4$.
The model parameters are the same as in Fig. \ref{fig:Anderson_phase}.\label{fig:QMI_scaling}}
\end{figure}

\textit{\textcolor{blue}{Quantum metric integral as a localization
diagnostic.---}}The quantum metric integral (QMI) can also provide
a complementary geometric probe of localization \citep{Resta99prl,Marzari97prb}.
Consider a general dispersive band with Fermi energy at $E_{F}$.
For the occupation-weighted projector $P(\mathbf{k})$, we define
the total QMI $\mathcal{G}_{\alpha\beta}=\frac{1}{2}\int_{{\rm BZ}}\frac{d^{2}k}{(2\pi)^{2}}{\rm Tr}\left[\partial_{\alpha}P(\mathbf{k})\partial_{\beta}P(\mathbf{k})\right]=\mathcal{G}^{{\rm sea}}_{\alpha\beta}+\mathcal{G}^{{\rm FS}}_{\alpha\beta}$
\citep{Flat2026SM}. The two contributions have distinct physical
origins: $\mathcal{G}^{{\rm sea}}_{\alpha\beta}$ is from the states
below Fermi energy and $\mathcal{G}^{{\rm FS}}_{\alpha\beta}$ is
from the states at Fermi surface. For a dispersive metal, the $\mathcal{G}^{{\rm FS}}_{\alpha\beta}$
dominants and reflects conducting states. In the ballistic regime
$L\ll\ell_{{\rm tr}}$, it scales with the number of transverse channels
$N_{\mathrm{ch}}$ and thus the system size $L$, i.e. $\mathcal{G}^{{\rm FS}}_{\alpha\alpha}(L)\propto N_{{\rm ch}}\propto L$
\footnote{In the diffusive regime $L\gg\ell_{{\rm tr}}$, elastic broadening
regularizes the Fermi-surface singularity and it is related to the
longitudinal conductivity $\mathcal{G}^{{\rm FS}}_{\alpha\beta}=\frac{\hbar}{2\pi e^{2}}\sigma^{{\rm D}}_{\alpha\beta}$}. For an localized state, in contrast, the Fermi-surface contribution
is cut off at the localization length and $\mathcal{G}_{\alpha\alpha}(L)$
approaches a finite thermodynamic value \citep{Resta99prl}. Flat-band
transport exhibits a qualitatively different size dependence. The
conventional ballistic contribution is absent, and the leading size
dependence is inherited from quantum interference. The logarithmic
conductivity correction implies $\mathcal{G}_{\alpha\alpha}(L)=\mathcal{G}_{0}+a\ln\left(\frac{L}{\ell_{{\rm qm}}}\right)+\cdots,$
with $a>0$ in the weak-antilocalization regime for the class AII.

Figure \ref{fig:QMI_scaling}(a) compares the occupied-state QMI as
a function of energy for several sizes $L_{y}$ at fixed $W/t=2$.
The vertical guides indicate the three energies examined in panel
(b). At $E_{F}/t=1.57$, the blue data are fitted by $\mathcal{G}_{\alpha\alpha}\propto L$
only for $\ln L\leqslant4$. Deviations at larger sizes suggest a
crossover toward diffusion regime. For the flat-band Anderson metal
at $E_{F}/t=-0.05$, the orange data grow approximately linearly in
$\ln L$, consistent with logarithmic growth. By contrast, for an
insulating state at $E_{F}/t=0.66$, the green data approach saturation,
signaling localization. Thus we summarize these distinct scaling form
as

\begin{equation}
\mathcal{G}_{\alpha\alpha}(L)\sim\begin{cases}
A_{{\rm bal}}L+B_{{\rm bal}}, & \text{ballistic dispersive metal},\\
\mathcal{G}_{0}+A_{{\rm qm}}\ln(L/\ell_{{\rm qm}}), & \text{flat-band Anderson metal},\\
\mathcal{G}_{\infty}+A_{{\rm loc}}e^{-L/\xi}, & \text{insulating regime},
\end{cases}\label{eq:QMI_three_regimes}
\end{equation}
where $A_{{\rm bal}}$, $A_{{\rm qm}}$, $A_{{\rm loc}}$, $\mathcal{G}_{0}$
and $\mathcal{G}_{\infty}$ are some fitting constants. Thus the crossover
of QMI scaling from the anomalous logarithmic dependence to a saturation
form provides a geometric signature of flat-band MIT.

\textit{\textcolor{blue}{Discussion and conclusions.---}}In summary,
we have revealed the crucial role of quantum metric in determining
the transport properties of disordered flat bands. Quantum metric
enables a diffusive metallic state out of flat-band localization,
which is governed by a modified quantum-geometric Einstein relation.
The quantum metric takes over the conventional diffusive constant
and sets a new length scale for quantum interference correction. Finite-size
scaling of the localization length and the conductance reveals a clear
metal-insulator transition of the flat-band metal. The involvement
of flat-band quantum metric leads to a novel hybridized beta function
that differs from the conventional 2D symplectic form.

Our general predictions are experimentally relevant to many 2D flat-band
materials. Notably, the dice-lattice flat band has been experimentally
realized in the layered material YCl \citep{Geng26NC}. It is found
that the Fermi level determining transport locates exactly at the
flat band. Since the analysis does not rely on exact flatness of flat
bands, our results can also be applied to twisted Morié structures
\citep{Bistritzer11pnas,Cao18Nature,WuF19prl,LiuY26nsr}, pyrochlore
lattice \citep{Wakefield23Nature}, and other designed 2D lattices
\citep{LiH25prl}, which show high tunability with controllable parameters.

\textit{\textcolor{blue}{Acknowledgments.---}}We thank Shihao Bi,
Zhou Li, and Weiwei Chen for helpful discussions. B.F. was financially
supported by National Natural Science Foundation of China (Grants
No.12504049), Guangdong Province Introduced Innovative R\&D Team Program
(Grant No. 2023QN10X136), Guangdong Basic and Applied Basic Research
Foundation No. 2024A1515010430 and 2023A1515140008), Quantum Science
Center of Guangdong-Hong Kong-Macao Greater Bay Area (Grant No. GDZX230005).
C.A.L. was supported by the starup funding at HFNL (No. QD2022600001).

 \bibliographystyle{apsrev4-2}
\bibliography{Refsdata}

\clearpage\onecolumngrid 
\begin{center}
\textbf{END MATTER} 
\par\end{center}

\vspace{9pt}

\textit{\textcolor{blue}{Comparison of transport features between
a conventional metal and quantum-geometric flat-band metal.}}---The
crucial difference of quantum transport features between flat bands
and conventional metals are summarized below for a comparison. Table~\ref{tab:em:compare}
contrasts the disorder-controlled scales of a dispersive metal with
the geometric scales of the flat-band metal. The bare-conductivity
derivation and conserving corrections are given in the SM \citep{Flat2026SM}.

\noindent\EMcaption{table}{Weak-disorder transport at the band
center in two dimensions. Flat-band entries show the bare, isolated-band
geometric scales; the conserving response is derived in the SM. $\Gamma=-\mathrm{Im}\Sigma^{R}$
is the conventional elastic broadening, with $\tau_{e}=\hbar/(2\Gamma)$;
$\Gamma_{f}$ and $\tau=\hbar/(2\Gamma_{f})$ are their flat-band
counterparts at $E=0$. The transport time $\tau_{{\rm tr}}$ is kept
distinct.\label{tab:em:compare}}\begingroup 
\global\long\def\arraystretch{1.28}%
\setlength{\tabcolsep}{5pt} \begin{tabular}[b]{@{}p{.205\textwidth}p{.365\textwidth}p{.365\textwidth}@{}}
\toprule
 & \textbf{Conventional dispersive metal} & \textbf{Quantum-geometric flat-band metal}\\
\midrule
Clean intraband current & Nonzero velocity; finite Drude weight & Vanishing projected velocity and Drude weight\\
Disorder broadening & $\Gamma\propto W^2$, $\tau_e\propto W^{-2}$ & $\Gamma_f\propto W$, $\tau\propto W^{-1}$\\
Density of states & Approximately independent of $W$ & $\rho_f(0)\propto W^{-1}$\\
Diffusion scale & $\mathcal D\sim v_F^2\tau_{\rm tr}$ & $\mathcal D^f=\ell_{{\rm qm},x}^2/(2\tau)\propto W$\\
Microscopic length & Mean free path $v_F\tau_{\rm tr}$ & Quantum-metric length $\ell_{{\rm qm},x}$\\
Conductivity scale & $\sigma\propto\tau_{\rm tr}$ & Bare $W^0$ scale set by $\mathcal G_{xx}$\\
Class-AII interference & Disorder-dependent; cutoff $\ell_{\mathrm{tr}}$ & Geometric cutoff $\ell_{\rm qm}$\\
\bottomrule
\end{tabular}\endgroup{}{}{}{}{}{}{}{}{}{}{}{}{}{}{}{}

\vspace{9pt}
 \twocolumngrid\raggedbottom\setlength{\parskip}{0pt} 
\begin{center}
\includegraphics[width=0.9\columnwidth]{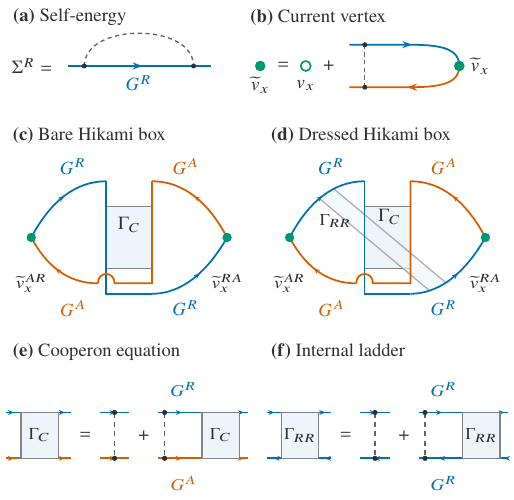} 
\par\end{center}

\EMcaption{figure}{Transport diagrams: (a) SCBA self-energy; (b)
current ladder; (c) four-propagator Hikami box; (d) internally $RR$-dressed
box; (e) Cooperon equation; (f) internal $RR$ ladder. Blue/orange
lines are $G^{R/A}$, dashed lines are disorder contractions, and
open/filled green vertices are bare/corrected currents. Crossings
without dots are not junctions. Panel (c) with bare external currents
gives the box evaluated below. The corrected vertices shown in (c),
the dressing in (b), (d), and (f), and the $AA$ partner of (d) are
treated in the SM.\label{fig:em:diagrams}}

\textcolor{blue}{\emph{From the Hikami box to quantum interference.}}---
The Cooperon {[}Fig.~\ref{fig:em:diagrams}(e){]} sums time-reversed
paths; the Hikami box {[}Fig.~\ref{fig:em:diagrams}(c){]} couples
their coherent return to two current insertions. The SCBA propagators
and bare current blocks are 

\begin{align}
G^{R/A}_{\mathbf{k}}(E) & =[E-H_{0}(\mathbf{k})-\Sigma^{R/A}(E)]^{-1},\nonumber \\
A_{x}(\mathbf{k}) & =G^{A}_{\mathbf{k}}v_{x}(\mathbf{k})G^{R}_{\mathbf{k}},\nonumber \\
B_{x}(\mathbf{k}) & =G^{R}_{-\mathbf{k}}v_{x}(-\mathbf{k})G^{A}_{-\mathbf{k}}.\label{eq:em:green_blocks}
\end{align}
At $E=0$, the projected soft mode is $R_{C}=P_{0}U^{\dagger}_{T}/2$,
where $P_{0}=P_{1}+P_{2}$ projects onto the rim sites, including
spin degrees of freedom. Its static Cooperon residue is $\Gamma^{{\rm sing}}_{C}=\gamma|R_{C}\rangle\langle R_{C}|/(\kappa^{f}_{ij}q_{i}q_{j})$,
with $\gamma=W^{2}A_{c}/12$. Contracting this residue with the two
current blocks gives 

\begin{align}
\delta\sigma^{{\rm bare,proj}}_{xx} & =\frac{e^{2}\hbar\gamma}{2\pi}\mathrm{Re}\int_{\mathbf{q}}\frac{{\displaystyle \int_{\mathbf{k}}\mathrm{Tr}[A_{x}R_{C}B^{T}_{x}R^{*}_{C}]}}{\kappa^{f}_{ij}q_{i}q_{j}}.\label{eq:em:interference_contraction}
\end{align}
Here $\int_{\mathbf{p}}=\int d^{2}p/(2\pi)^{2}$; the Cooperon retains
the small momentum $\mathbf{q}$, while the smooth current blocks
are evaluated at $\mathbf{q}=0$.

The sign follows explicitly from $\mathcal{T}=U_{T}\mathcal{K}$.
In the spin basis $U_{T}=I_{3}\otimes i\sigma_{y}$, $\mathcal{T}^{2}=U_{T}U^{*}_{T}=-I$
and $U^{T}_{T}=U^{\dagger}_{T}=-U_{T}$. Time-reversal symmetry gives 

\begin{align}
U_{T}[G^{R/A}_{-\mathbf{k}}]^{T}U^{\dagger}_{T} & =G^{R/A}_{\mathbf{k}},\nonumber \\
U_{T}v^{T}_{x}(-\mathbf{k})U^{\dagger}_{T} & =-v_{x}(\mathbf{k}),\nonumber \\
U_{T}B^{T}_{x}U^{\dagger}_{T} & =-A_{x}.\label{eq:em:TR_blocks}
\end{align}
Since $P_{0}$ is real and commutes with $U_{T}$, the contraction
becomes 

\begin{align}
\mathrm{Tr}[A_{x}R_{C}B^{T}_{x}R^{*}_{C}] & =-\tfrac{1}{4}\mathrm{Tr}[A_{x}P_{0}U_{T}B^{T}_{x}U^{\dagger}_{T}P_{0}]\nonumber \\
 & =+\tfrac{1}{4}\mathrm{Tr}[A_{x}P_{0}A_{x}P_{0}].\label{eq:em:TR_sign}
\end{align}
The first minus sign is the extra sign from $\mathcal{T}^{2}=-1$;
the second comes from the time-reversal-odd current. They cancel,
giving the positive class-AII interference correction: $A_{x}=A^{\dagger}_{x}$
makes the final trace nonnegative. Thus Eq.~(\ref{eq:em:interference_contraction})
is $(e^{2}/h)\int_{\mathbf{q}}\mathcal{H}^{{\rm bare}}_{xx}/(\kappa^{f}_{ij}q_{i}q_{j})$,
with the bare box defined in Eq.~(\ref{eq:em:strictly_bare_box}).
The metric dependence and resulting logarithm are evaluated next.

\textcolor{blue}{\emph{How the quantum metric enters interference.}}---
The metric enters both the Cooperon pole and the bare Hikami box in
Fig.~\ref{fig:em:diagrams}(c). We work at the band center in the
weak-disorder, isolated-flat-band limit. Let $P_{f}(\mathbf{k})$
project onto the Kramers pair, $\int_{\mathbf{k}}=\int_{{\rm BZ}}d^{2}k/(2\pi)^{2}$,
and $\partial_{i}=\partial/\partial k_{i}$. The metric and its length
scale are 

\begin{equation}
g^{f}_{ij}=\tfrac{1}{2}\mathrm{Tr}[(\partial_{i}P_{f})(\partial_{j}P_{f})],\qquad\ell^{2}_{{\rm qm},x}=A_{c}\int_{\mathbf{k}}g^{f}_{xx}.\label{eq:em:projector_metric}
\end{equation}
Here $A_{c}$ is the unit-cell area and $\tau=\hbar/[2\Gamma_{f}(0)]$
is the SCBA elastic lifetime. For $P_{\pm}=P_{f}(\mathbf{k}\pm\mathbf{q}/2)$,
the overlap expansion is 

\begin{equation}
\mathrm{Tr}(P_{+}P_{-})=2-q_{i}q_{j}g^{f}_{ij}(\mathbf{k})+O(q^{4}).\label{eq:em:metric_overlap}
\end{equation}
The constant is two because the projector includes the Kramers pair.
Holding the charge-mode eigenmatrix fixed in the projected Cooperon
therefore gives 

\begin{align}
1-\lambda^{f}_{C}(\mathbf{q}) & =\kappa^{f}_{ij}q_{i}q_{j}+O(q^{4}),\nonumber \\
\kappa^{f}_{ij} & =\frac{A_{c}}{2}\int_{\mathbf{k}}g^{f}_{ij},\qquad\kappa^{f}_{xx}=\frac{\ell^{2}_{{\rm qm},x}}{2}.\label{eq:em:bare_stiffness}
\end{align}
With the SCBA frequency coefficient $\tau$, it gives the diffusion
pole $[i\omega\tau+\kappa^{f}_{ij}q_{i}q_{j}]^{-1}$, where $\mathcal{D}^{f}_{ij}=\kappa^{f}_{ij}/\tau$.

To calculate the bare four-propagator Hikami box, we use the bare
current $v_{x}=\hbar^{-1}\partial_{x}H_{0}$ and the SCBA Green functions.
Introduce $\mathcal{A}_{x}=i[\partial_{x}P_{f},P_{f}]$. The projector
identity $P_{f}(\partial_{x}P_{f})P_{f}=0$ implies 

\begin{equation}
\frac{1}{2}\mathrm{Tr}\mathcal{A}^{2}_{x}=\frac{1}{2}\mathrm{Tr}(\partial_{x}P_{f})^{2}=g^{f}_{xx}.\label{eq:em:bare_box_metric_identity}
\end{equation}
The leading inter-band current block in Eq.~(\ref{eq:em:green_blocks})
is $A_{x}\simeq-2\tau\mathcal{A}_{x}/\hbar^{2}$. Using the positive
contraction in Eq.~(\ref{eq:em:TR_sign}) gives 

\begin{align}
\mathcal{H}^{{\rm bare}}_{xx} & =\frac{\hbar^{2}\gamma}{4}\mathrm{Re}\int_{\mathbf{k}}\mathrm{Tr}[A_{x}P_{0}A_{x}P_{0}]\nonumber \\
 & =\frac{A_{c}}{2}\int_{\mathbf{k}}\mathrm{Tr}\mathcal{A}^{2}_{x}=A_{c}\int_{\mathbf{k}}g^{f}_{xx}=\ell^{2}_{{\rm qm},x}.\label{eq:em:strictly_bare_box}
\end{align}
Here $P_{0}\mathcal{A}_{x}P_{0}=\mathcal{A}_{x}$ and $\gamma\tau^{2}/\hbar^{2}=A_{c}/2$
at the band center. The trace includes both spins. The finite bare
box thus comes entirely from quantum geometry, even though the projected
bare velocity vanishes.

Using the same fixed-mode projection in the pole, isotropy of the
system implies $\mathcal{H}^{{\rm bare}}_{xx}=2\kappa^{f}$ and

\begin{align}
\delta\sigma^{{\rm bare,proj}}_{xx} & =\frac{e^{2}}{h}\int_{L^{-1}<q<\ell^{-1}_{{\rm qm}}}\frac{d^{2}q}{(2\pi)^{2}}\frac{\ell^{2}_{{\rm qm},x}}{\kappa^{f}q^{2}}\nonumber \\
 & =\frac{e^{2}}{\pi h}\ln\frac{L}{\ell_{{\rm qm}}}.\label{eq:em:bare_projected_log}
\end{align}
The same metric weight appears in the numerator and denominator, thus
it cancels from the logarithmic coefficient. Its physical role remains
in the diffusion scale and the microscopic cutoff $\ell_{{\rm qm}}$,
where $\ell^{2}_{{\rm qm}}=\ell^{2}_{{\rm qm},x}+\ell^{2}_{{\rm qm},y}$.
This geometric length is independent of $W$ at leading order for
a fixed projector and disorder structure. This bare, fixed-mode calculation
displays the geometric origin of the logarithm behavior. It does not
identify an individual diagram with the complete response. The current-vertex
correction, relaxation of the internal Cooperon modes, and additional
Hikami attachments are treated together in the SM \citep{Flat2026SM}.
\end{document}